\documentclass[11pt,a4paper]{article}

\usepackage[T1]{fontenc}
\usepackage[utf8]{inputenc}
\usepackage{amsmath,amssymb,amsthm}
\usepackage{graphicx}
\usepackage{booktabs}
\usepackage{siunitx}
\usepackage[margin=2.5cm]{geometry}
\usepackage[hidelinks]{hyperref}
\hypersetup{pdftitle={Hyperbolic Geometry of Correlation}, pdfauthor={Egor S. Galkin}}
\usepackage{microtype}
\usepackage{caption}
\usepackage{enumitem}
\theoremstyle{plain}
\newtheorem{theorem}{Theorem}
\newtheorem{proposition}[theorem]{Proposition}
\newtheorem{lemma}[theorem]{Lemma}
\theoremstyle{definition}
\newtheorem{remark}[theorem]{Remark}

\newcommand{\dd}{\mathrm{d}}
\newcommand{\artanh}{\operatorname{artanh}}
\newcommand{\arcsinh}{\operatorname{arcsinh}}
\newcommand{\Hyp}{\mathbb{H}^2}
\newcommand{\SPD}{\mathrm{SPD}}
\newcommand{\bp}{\,\text{bp}}

\title{\textbf{Hyperbolic Geometry of Correlation}}

\author{Egor S. Galkin\\ \small Nyquist Research}
\date{\today}

\begin{document}
\maketitle

\begin{abstract}
\noindent
We study what diffusion geometry explains about volatility smiles and
which features require a model of the dynamics or a check against data.
Using the established hyperbolic representation of SABR, we express a
fixed-strike curve as a hypercycle with distance $|\artanh\rho|/\nu$ from
its reference geodesic and give an equivalent decomposition of Hagan's
$x$-function. A related distance identity holds on the normalized shape
space of $2\times2$ covariance matrices. These identities motivate, but
do not establish, the empirical results.
In the FX sample, profiling single-tenor SABR smiles leaves $\beta$
weakly identified at bid--ask resolution. Leading-order fits at one
month rank the $p=0$ volatility-elasticity case ahead of SABR, but the
median error advantage is smaller than one basis point. Across three
tenors, the median one-month fitting error falls from $11.9\bp$ for Heston
to $6.1\bp$ for Bates, although jump size and intensity are poorly
identified separately. A power law fits the maturity profile of the
inferred skew better than one-factor mean-reverting SABR on 68\,\% of
the constant-sign observations; this comparison does not establish
rough volatility. In a separate out-of-sample ETF experiment, geometric
covariance averages understate realised portfolio risk in the tested
configurations; a Gaussian control and a Wishart adjustment illustrate
how estimation noise can contribute. A Lean formalization of selected
algebraic steps accompanies the paper; computational code and data are
available on request.

\end{abstract}

\tableofcontents

\section{Introduction}

In mathematical finance, differential geometry is a means of derivation rather than
only a descriptive language. If the state process is given by a stochastic
differential equation with diffusion matrix $a(\theta)$, then $g=a^{-1}$ defines a
Riemannian metric, and Varadhan's asymptotics \cite{Varadhan1967} relate the
transition probability to geodesic distance:
\begin{equation}
\lim_{t\to0} \; t\,\log p_t(\theta_0,\theta) \;=\; -\tfrac12\, d_g(\theta_0,\theta)^2 .
\label{eq:varadhan}
\end{equation}
For volatility models this gives the smile in terms of the distance to a strike
line \cite{BBF2004,HL2008}; for covariance matrices it gives invariant means and
interpolations \cite{Moakher2005,Pennec2006,Arsigny2007}.

SABR's connection to hyperbolic geometry is established in the
literature \cite{Lesniewski2002,HLW2005,GHJ2016}. We use it as a starting
point, not as a claim of priority. The geometric part puts the SABR
strike-line hypercycle and the normalized covariance distance identity
into comparable form, and makes explicit which transformations preserve
the leading-order distance. The empirical part (Section~\ref{sec:market})
asks what single-tenor FX quotes can identify, how Heston and Bates fit
across tenors, and whether a mean-reverting specification with SABR's
diffusion geometry captures the observed maturity profile of the skew.
A separate ETF experiment tests the practical limits of geometric
covariance averaging.

\paragraph{Status convention.} Every statement below is labelled as follows.
\textbf{(exact)}: proved symbolically, computer-algebra residual identically
zero; \textbf{(measured)}: a numerical result with stated accuracy;
\textbf{(known)}: present in the literature, reproduced and verified here. The algebraic core of Theorem~\ref{thm:hyper}, of the curvature values in
Section~\ref{sec:spd} and of Proposition~\ref{prop:gauge} is also checked in Lean~4;
the transcendental functions and derivatives are not (see Reproducibility).

\section{The SABR metric and its curvature}
\label{sec:metric}

Under the forward measure the SABR model reads
\begin{equation}
\dd F_t=\sigma_t F_t^{\beta}\,\dd W^1_t,\qquad
\dd\sigma_t=\nu\,\sigma_t\,\dd W^2_t,\qquad
\dd\langle W^1,W^2\rangle_t=\rho\,\dd t .
\label{eq:sabr}
\end{equation}
The diffusion matrix in $(F,\sigma)$ coordinates and its inverse give the metric.
Passing to the coordinate that flattens the CEV nonlinearity,
\begin{equation}
x=\frac{F^{1-\beta}}{1-\beta}\quad(\log F \text{ when }\beta=1),
\label{eq:xcoord}
\end{equation}
removes the explicit $F$-dependence, and the subsequent whitening change of
variables
\begin{equation}
\xi=\frac{x-\rho\sigma/\nu}{\sqrt{1-\rho^2}},\qquad \eta=\frac{\sigma}{\nu}
\label{eq:whiten}
\end{equation}
gives \textbf{(exact)}
\begin{equation}
\boxed{\;\dd s^2=\frac{\dd\xi^2+\dd\eta^2}{\nu^2\eta^2}\;}
\label{eq:poincare}
\end{equation}
This is the Poincar\'e metric multiplied by $\nu^{-2}$ on the image of
the admissible SABR state domain, so distances scale by $\nu^{-1}$.
For related coordinate maps and their domains, see
\cite[Section~2]{GHJ2016}. Our use of this representation is to describe
the fixed-strike curve; the metric identity alone does not determine the
full transition law.

Direct computation of the Christoffel symbols gives
$\Gamma^\xi_{\xi\eta}=-1/\eta$, $\Gamma^\eta_{\xi\xi}=+1/\eta$,
$\Gamma^\eta_{\eta\eta}=-1/\eta$, whence $\mathrm{Ric}=-\nu^2 g$, scalar curvature
$R=-2\nu^2$, and \textbf{(exact)}
\begin{equation}
K=-\nu^2 .
\label{eq:K}
\end{equation}
The curvature of the state space equals minus the squared volatility of volatility
($K=-\nu^2$).
Geodesics are semicircles centred on $\eta=0$ together with vertical rays; for the
unit-speed semicircle $\xi(t)=c+r\tanh(\nu t)$, $\eta(t)=r\,\mathrm{sech}(\nu t)$
the geodesic-equation residual vanishes identically and $|\dot\gamma|_g\equiv1$.

\section{Correlation as a distance: the hypercycle theorem}
\label{sec:hyper}

\subsection{The strike line is a hypercycle}

An option struck at $K$ corresponds not to a point but to a \emph{line} in state
space, the set $L_K=\{(x,\sigma): x=x_K\}$, because the terminal volatility is
not fixed. In coordinates \eqref{eq:whiten} this line is a Euclidean straight line
\textbf{(exact)},
\begin{equation}
\xi(\eta)\big|_{L_K}=\frac{x_K-\rho\,\eta}{\sqrt{1-\rho^2}},
\label{eq:strikeline}
\end{equation}
inclined to the vertical at an angle $\theta$ satisfying \textbf{(exact)}
\begin{equation}
\cos\theta=\sqrt{1-\rho^2},\qquad \sin\theta=|\rho| .
\label{eq:angle}
\end{equation}
Correlation is the sine of the angle between the strike line and the vertical
geodesic.

\begin{lemma}[distance to a vertical geodesic]
\label{lem:foot}
For the geodesic $\{\xi=c\}$ and a point $(\xi,\eta)$, $\eta>0$, minimising
$\cosh d(t)=1+\big[(\xi-c)^2+(\eta-t)^2\big]/(2\eta t)$ over the foot parameter
$t>0$ gives $t^*=\sqrt{(\xi-c)^2+\eta^2}$ and, after simplification,
\textbf{(exact)}
\begin{equation}
\sinh d_{\min}=\frac{|\xi-c|}{\eta}.
\label{eq:hypdist}
\end{equation}
\end{lemma}

\begin{theorem}[hypercycle theorem]
\label{thm:hyper}
The strike line $L_K$ is a hypercycle (equidistant curve) of the vertical geodesic
$\{\xi=x_K/\sqrt{1-\rho^2}\}$ passing through the same boundary point. The constant
distance is
\begin{equation}
\boxed{\;\delta=\frac{|\artanh\rho|}{\nu}\qquad\Longleftrightarrow\qquad |\rho|=\tanh(\nu\delta)\;}
\label{eq:rhotanh}
\end{equation}
\end{theorem}

\begin{proof}
Substitute $c=x_K/\sqrt{1-\rho^2}$ and \eqref{eq:strikeline} into
\eqref{eq:hypdist}:
\begin{equation}
u(\eta)=\frac{\xi(\eta)-c}{\eta}=-\frac{\rho}{\sqrt{1-\rho^2}} ,
\label{eq:ucancel}
\end{equation}
and the $\eta$-dependence cancels identically \textbf{(exact)}, which is the
definition of a hypercycle. Further, $\sinh(\artanh\rho)=\rho/\sqrt{1-\rho^2}$
holds algebraically, whence $\delta=|\artanh\rho|$ in the unit-curvature convention
and $\delta=|\artanh\rho|/\nu$ in the metric \eqref{eq:poincare}.
\end{proof}

\begin{figure}[t]
\centering
\includegraphics[width=\textwidth]{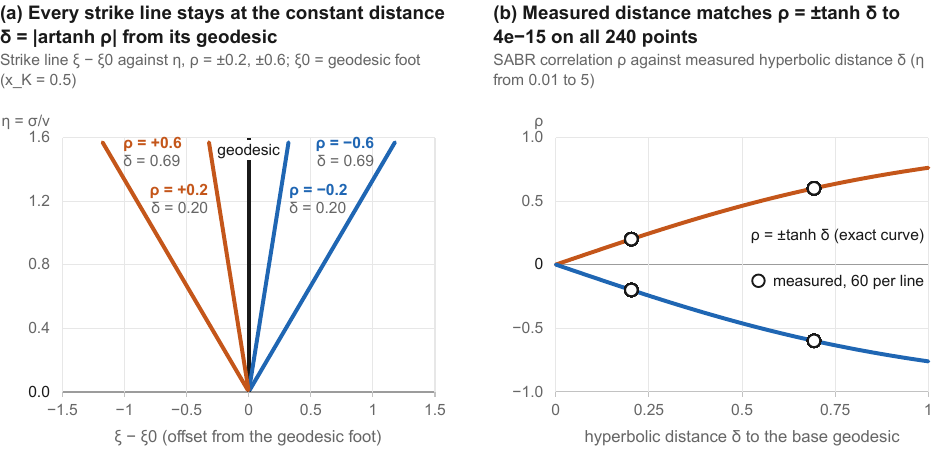}
\caption{Correlation as a distance. \textbf{(a)}~Strike lines for $\rho=\pm0.2$ and
$\pm0.6$ ($x_K=0.5$), each drawn relative to the foot $\xi_0$ of its vertical geodesic
(solid black line), are hypercycles of that geodesic: the distance
$\delta=|\artanh\rho|$ is constant along each; the strike line for $\rho=0$ would
coincide with the geodesic. \textbf{(b)}~Measured distance
$\delta=\arcsinh(|\xi-\xi_0|/\eta)$ at 60 points per line ($0.01\le\eta\le5$) against
the exact curve $\rho=\pm\tanh\delta$; along each line $\delta$ varies by at most
$\num{8.1e-15}$ and differs from $|\artanh\rho|$ by at most $\num{5.8e-15}$.}
\label{fig:hyper}
\end{figure}

The sign of $\rho$ is not lost: it fixes the side of the geodesic on which the strike
line lies (consequence~2 below). Numerically, as $\eta$ varies over three orders of
magnitude ($0.01\le\eta\le10$, $\rho=-0.4$), the standard deviation of $\delta$ along a
strike line is $\num{1.6e-15}$ and its range is $\num{9.4e-15}$ \textbf{(measured)}; on
the four lines of Fig.~\ref{fig:hyper} ($0.01\le\eta\le5$) the range is at most
$\num{8.1e-15}$. In an independent check ($\eta$ from $0.05$ to $7$, a factor of 140,
on grids of 6 and 400 points; $x_K=\ln 1.15$ with $\rho\in\{-0.7,-0.3,0.5\}$ and
$x_K=0.5$ with $\rho\in\{-0.6,-0.2,0.4\}$) the spread is at most $\num{3.0e-15}$. This
is rounding error: the difference $\xi(\eta)-c$ computed by subtraction loses accuracy
as $|x_K|/\eta$ grows. Written without subtraction, as $-\rho\eta/\sqrt{1-\rho^2}$ in
\eqref{eq:ucancel}, it gives a spread of at most $\num{2.2e-16}$ in all these cases,
the double-precision machine epsilon.

\subsection{Three consequences}

Theorem~\ref{thm:hyper} immediately explains three properties of the model that are
usually described separately.

\begin{enumerate}[leftmargin=*,itemsep=0.3em]
\item $\rho=0\iff\delta=0$: the fixed-strike curve coincides with its
reference geodesic. At $\rho=0$, $x_H(z)=\arcsinh z$ and $z/x_H(z)$
is even in $z$. This does not remove the CEV backbone contribution
to the skew of the lognormal implied smile when $\beta\ne1$
\cite{Hagan2002}.
\item The sign of $\rho$ fixes the side of the reference geodesic on
which the strike curve lies. It describes the orientation of the
correlation contribution, not the sign of the full smile skew.
\item With $\nu$ fixed, $|\rho|\to1$ gives $\delta\to\infty$.
At $|\rho|=1$ the diffusion covariance is singular and the coordinate
map \eqref{eq:whiten} no longer applies.
\end{enumerate}

\subsection{Decomposition of Hagan's function}

The distance from the initial state $(x_F,\alpha)$ to the strike line follows from
minimising over the terminal volatility; the stationarity condition gives
\textbf{(exact)}
\begin{equation}
\sigma^*=\sqrt{\alpha^2+2\rho\alpha\nu u+\nu^2u^2},\qquad u=x_K-x_F ,
\label{eq:sigmastar}
\end{equation}
so the radical $\sqrt{1-2\rho z+z^2}$ of Hagan's formula
\cite{Hagan2002} is $\sigma^*/\alpha$, where $\sigma^*$ is the optimal terminal volatility.
Substituting back gives $\nu d=|x_H(z)|$ with
\begin{equation}
x_H(z)=\log\frac{\sqrt{1-2\rho z+z^2}-\rho+z}{1-\rho},\qquad
z=\frac{\nu}{\alpha}\,(x_F-x_K),
\label{eq:xH}
\end{equation}
Thus the unsigned distance is $|x_H(z)|/\nu$, with the sign of
$x_H(z)$ fixed by the signed strike coordinate $z$
\textbf{(exact)}, numerically to $\num{3.0e-13}$ \textbf{(measured)}.

\begin{proposition}[isometry plus shift]
\label{prop:decomp}
\begin{equation}
\boxed{\;x_H(z)=\arcsinh\frac{z-\rho}{\sqrt{1-\rho^2}}\;+\;\artanh\rho\;}
\label{eq:decomp}
\end{equation}
\end{proposition}

\begin{proof}
The derivatives agree: both equal $1/\sqrt{1-2\rho z+z^2}$, which follows from the
exact radicand identity $(1-\rho^2)+(z-\rho)^2=1-2\rho z+z^2$ \textbf{(exact)}. The
values at $z=0$ agree (both vanish) by virtue of the auxiliary identity
$\arcsinh\!\big(\rho/\sqrt{1-\rho^2}\big)=\artanh\rho$. Equal derivatives everywhere
plus equality at one point give identity of the functions.
\end{proof}

A numerical check on the grid $z\in[-8,8]\times\rho\in[-0.95,0.95]$ gives a residual
of $\num{2.1e-13}$ \textbf{(measured)}. The first term has the form of the zero-correlation signed
$x$-function evaluated at an affine transform of $z$; the second is the
offset that makes $x_H(0)=0$. This interpretation concerns the
leading-order distance factor. It does not assert an isometry between
full implied smiles at different correlations; finite-maturity
corrections involve additional terms \cite{Hagan2002,Paulot2009}.

\subsection{The prefactor as an arc length}

The factor $(FK)^{(1-\beta)/2}$ and the series
$1+\omega^2L^2/24+\omega^4L^4/1920+\dots$ in the denominator of Hagan's formula
($\omega=1-\beta$, $L=\log(F/K)$) also carry an exact geometric meaning
\textbf{(exact)}:
\begin{equation}
u=(FK)^{\omega/2}\,\frac{\sinh(\omega L/2)}{\omega/2},
\label{eq:arclen}
\end{equation}
that is, the \emph{exact CEV arc length} rewritten through the geometric
mean; the coefficients $1/24$ and $1/1920$ are those of the $\sinh$ series. The
numerical residual of the identity is $\num{1.1e-15}$ \textbf{(measured)}.

\begin{remark}[error source at $\beta<1$]
Decomposing Hagan's formula into independent approximations shows that truncating
the series \eqref{eq:arclen} costs less than $0.1\bp$ for $\beta\ge0.3$, whereas
substituting the same truncated $u$ into the \emph{argument} $z$ of $x_H$ accounts
for 86 of the $118\bp$ discrepancy at $\beta=0.3$ \textbf{(measured)}. Replacing it
by the exact geodesic distance removes this dominant component. The same
replacement was proposed in~\cite{Obloj2007} on the basis of~\cite{BBF2004}; the
equivalent-CEV-volatility approximation of~\cite{Choi2019} uses it in the leading-order term.
\end{remark}

\section{The gauge structure of the parameters}
\label{sec:gauge}

The hypercycle structure leads to the question of which parameters change the
geometry and which merely move points on a fixed geometry.

\begin{proposition}[gauge group]
\label{prop:gauge}
The two-parameter affine (Borel) subgroup of $\mathrm{PSL}(2,\mathbb{R})$,
\begin{equation}
M(A,C)=\begin{pmatrix}\sqrt{A} & C/\sqrt{A}\\[2pt] 0 & 1/\sqrt{A}\end{pmatrix},
\qquad \det M=1,\ A>0,\ C\in\mathbb{R},
\label{eq:gaugeM}
\end{equation}
acting, through $M(A,C/\sqrt{1-\rho^2})$ in the $(\xi,\eta)$ chart, as
$x_F\mapsto Ax_F+C$, $x_K\mapsto Ax_K+C$ (for every strike),
$\alpha\mapsto A\alpha$, with $\nu,\rho,\beta$ held fixed, leaves \emph{all}
geodesic distances $d(K)$ invariant.
\end{proposition}

That every element of $\mathrm{PSL}(2,\mathbb{R})$ is an isometry of the metric
\eqref{eq:poincare} is proved from scratch: $\operatorname{Im}w=\eta/|cz+d|^2$ and
$|\dd w/\dd z|^2=1/|cz+d|^4$, so the pullback ratio $\dd s'^2/\dd s^2=1$ identically
\textbf{(exact)}. Distance invariance is verified directly: for $A=1.7$, $C=0.35$,
$\beta=0.6$, $\nu=0.35$, $\rho=-0.4$ the maximum $|d(K)-d'(K)|$ over a 46-strike
grid is $\num{8.9e-15}$ \textbf{(measured)}; for instance $(F,\alpha)=(100,\,0.25)$
and $(389.226,\,0.425)$ give identical $d(K)$ at every strike.

The converse is verified too: no gauge element compensates a change of $\rho$ from
$-0.4$ to $0.1$ at more than one strike simultaneously (best achievable residual
$1.14$, against $\num{5e-15}$ for an actual gauge element) \textbf{(measured)}.

\begin{table}[t]
\centering
\caption{The role of the SABR parameters in the geometry.}
\label{tab:gauge}
\begin{tabular}{@{}lll@{}}
\toprule
Parameter & Role & Reason \\
\midrule
$\nu$ & geometric & $K=-\nu^2$ is a metric invariant \\
$\rho$ & geometric & fixes the hypercyclic offset $\artanh\rho$ \\
$\alpha,\,x_F,\,x_K$ & gauge & two-parameter affine subgroup of $\mathrm{PSL}(2,\mathbb{R})$ \\
$\beta$ & chart choice & \eqref{eq:xcoord} is a coordinate map \\
\bottomrule
\end{tabular}
\end{table}

\subsection{Where the invariance is observable and where it is hidden}
\label{sec:hidden}

Here the a-priori expectation proved \emph{wrong}. The invariance of $d(K)$ is in
general a \emph{hidden} symmetry, not an observable symmetry of the smile, because
$\sigma_{\mathrm{BS}}=|\log(F/K)|/d(K)$ contains the non-invariant factor
$|\log(F/K)|$, and the strike $K$ itself is a market observable that an isometry does
not preserve.

\begin{table}[t]
\centering
\caption{Smile discrepancy under gauge-equivalent parameters; all $d(K)$ are
invariant to $\num{1.5e-14}$. Grid of 46 strikes, $K\in[60,150]$
\textbf{(measured)}.}
\label{tab:invariance}
\begin{tabular}{@{}llr@{}}
\toprule
Transformation & $\beta$ & Smile discrepancy \\
\midrule
general gauge $A=1.7$, $C=0.35$ & 0.6 & up to $13.7\bp$ \\
translation only $A=1$, $C=0.7$ & 0.6 & up to $44.9\bp$ \\
translation only $A=1$, $C=0.7$ & 1.0 & \textbf{exactly 0} ($\num{1.1e-10}\bp$) \\
general gauge $A=1.7$, $C=0.7$ & 1.0 & up to $2075.5\bp$ \\
dilation only $C=0$, $A=2.2$ & 0.6 & \textbf{exactly 0} ($\num{5.8e-12}\bp$) \\
\bottomrule
\end{tabular}
\end{table}

Two exact observable sub-symmetries nonetheless exist
(Table~\ref{tab:invariance}): pure dilation at any $\beta$ (since
$F_{\text{of}}(Ax,\beta)=A^{1/(1-\beta)}F_{\text{of}}(x,\beta)$, dilation is a common
rescaling of $F$ and $K$ that preserves $\log(F/K)$) and pure translation at
$\beta=1$, where $x=\log F$ and the shift is $F\mapsto e^CF$. A control check: the
basis-point discrepancy computed directly agrees with the one reconstructed from the
$|\log(F/K)|$ mismatch alone to $\num{3.9e-12}$, so the entire residual is
attributable to that factor \textbf{(measured)}.

\section{Covariance matrices on the same plane}
\label{sec:spd}

\subsection{The isometry $\SPD(2)\cong\mathbb{R}_+\times\Hyp$}

The manifold of symmetric positive-definite $2\times2$ matrices with the
affine-invariant metric $\langle A,B\rangle_S=\operatorname{tr}(S^{-1}AS^{-1}B)$
splits into scale and shape \textbf{(known)}; the explicit map is \textbf{(exact)}
\begin{equation}
r=\frac{\log\det S}{\sqrt2},\qquad
\xi=\rho\,\frac{\sigma_1}{\sigma_2},\qquad
\eta=\sqrt{1-\rho^2}\,\frac{\sigma_1}{\sigma_2},
\label{eq:spdmap}
\end{equation}
\begin{equation}
\dd s^2_{\text{AI}}=\dd r^2+2\,\frac{\dd\xi^2+\dd\eta^2}{\eta^2}.
\label{eq:spdmetric}
\end{equation}
The shape factor thus carries the metric $2(\dd\xi^2+\dd\eta^2)/\eta^2$, twice the
unit Poincar\'e metric, so its Gauss curvature is $K=-1/2$ in this normalisation; with
the $\tfrac12\operatorname{tr}(\cdot)$ normalisation the shape factor is the unit
Poincar\'e plane, $K=-1$. Writing $d_{\Hyp}$ for the distance in the unit Poincar\'e
metric, the distance decomposes as
\begin{equation}
d_{\text{AI}}(S_1,S_2)=\sqrt{(r_1-r_2)^2+2\,d_{\Hyp}^2},
\label{eq:spddist}
\end{equation}
verified against $\|\log(S_1^{-1/2}S_2S_1^{-1/2})\|_F$ on 3000 random pairs:
maximum absolute error $\num{2.40e-13}$, relative error $\num{2.91e-14}$
\textbf{(measured)}.

\subsection{$\rho=\tanh(\text{distance})$ again}

The hypercycle structure of Section~\ref{sec:hyper} recurs here verbatim. Fixing
the volatility ratio $k=\sigma_1/\sigma_2$ and varying $\rho$ traces the geodesic
semicircle $\xi^2+\eta^2=k^2$; fixing $\rho$ and varying $k$ traces a straight ray
from the origin at angle $\arcsin\rho$. The hyperbolic distance from that ray to the
geodesic $\{\rho=0\}$ is constant to a standard deviation of $\num{2.65e-16}$ as $k$
varies by a factor of 20, and equals $|\artanh\rho|$ in $d_{\Hyp}$: for $\rho=0.9$ the
mean distance is $1.472219$ and $\tanh(1.472219)=0.900000$ \textbf{(measured)}. In the
affine-invariant metric the distance is $\sqrt2$ times larger, which is the same law
$|\rho|=\tanh(\sqrt{-K}\,d)$ as $|\rho|=\tanh(\nu\delta)$ for SABR with $K=-\nu^2$.

The coincidence of formulas has a common cause: both metrics are inverse-diffusion
(Fisher-information type) metrics on a two-parameter correlated-noise system, and
$\rho=\tanh d$ is the rapidity addition law of the M\"obius model. \emph{Correlation
is a hyperbolic distance wherever it enters a metric of this type.}

\subsection{Geodesic averaging: a refuted hypothesis}
\label{sec:swelling}

The expectation was standard: Euclidean averaging of covariances suffers from
determinant swelling, geodesic averaging does not, hence geodesic averaging is
better. The first half holds \textbf{(measured)}: the determinant swelling ratio
($\det$ of the mean relative to the geometric mean of the per-window determinants)
is $1.696$ and $2.467$ for 2- and 5-asset systems under Euclidean averaging, and
exactly $1.000$ under log-Euclidean averaging and the Karcher barycentre.

The second half is \emph{false}. Building the minimum-variance portfolio from each
averaged matrix and comparing the risk that the scheme reports for itself against
the risk realised under the true regime mixture (Table~\ref{tab:swelling}) gives a
26--37\,\% under-report for the geodesic schemes.

\begin{table}[t]
\centering
\caption{Self-reported versus realised risk. Two regimes (calm: correlation 0.2, low
volatility; crisis: 0.8, high volatility), 20 overlapping 63-day windows
\textbf{(measured)}.}
\label{tab:swelling}
\begin{tabular}{@{}llrrr@{}}
\toprule
System & Scheme & Reported & Realised & Error \\
\midrule
2 assets & Euclidean & 27.14\,\% & 26.80\,\% & $-1.3\,\%$ \\
2 assets & log-Euclidean & 21.35\,\% & 26.89\,\% & $+25.9\,\%$ \\
2 assets & Karcher & 21.43\,\% & 26.93\,\% & $+25.7\,\%$ \\
5 assets & Euclidean & 21.67\,\% & 21.71\,\% & $+0.1\,\%$ \\
5 assets & log-Euclidean & 16.02\,\% & 21.99\,\% & $+37.3\,\%$ \\
5 assets & Karcher & 16.29\,\% & 22.16\,\% & $+36.0\,\%$ \\
\bottomrule
\end{tabular}
\end{table}

The reason is elementary: the Karcher barycentre approximates a geometric
mean of variances, while realised risk over a regime mixture is governed by the
arithmetic mean, and $\mathrm{AM}\ge\mathrm{GM}$. The Euclidean mean, for all its
swelling, is the exact first moment of the mixture the portfolio will
experience.

\paragraph{Conclusion.} Geodesic averaging is the right tool for smoothing and
comparing covariance matrices and the \emph{wrong} tool for unconditional risk
estimation over a regime-mixing sample. Invariance does not imply unbiasedness. On market data
the under-report persists, but it is smaller and partly a matter of estimation noise
rather than regimes (Section~\ref{sec:market-cov}).

\subsection{Geodesic interpolation of stress scenarios}

The common argument that ``linear interpolation breaks positive definiteness'' is
\emph{false}: $\SPD(n)$ and the correlation elliptope are convex, so a linear path
between two admissible matrices never leaves the admissible set. A direct check
confirms this: the minimum eigenvalue never dropped below $0.003$ along the whole path
($5\times5$) \textbf{(measured)}. We do not use that argument.

The difference lies in speed and distortion. Both paths lie on the \emph{same}
hyperbolic line in shape space (residual $\num{1.4e-14}$ over 20 random pairs), but
the geodesic traverses it at constant speed (affine-fit residual of arc length
$\num{4.6e-15}$) whereas the linear path does not (residual $0.22$); and $\log\det$
is exactly affine along the geodesic but not along the linear path, which is the
direct source of swelling. The measured distortion on a calm-to-crisis path
(Table~\ref{tab:interp}) reaches 27--36\,\% in portfolio risk and up to 108\,\% in
the determinant. The distortion peaks mid-path, where the intermediate stress scenarios
lie.

\begin{table}[t]
\centering
\caption{Distortion of linear interpolation relative to the geodesic
\textbf{(measured)}.}
\label{tab:interp}
\begin{tabular}{@{}llrr@{}}
\toprule
System & Quantity & Max.\ distortion & at $t$ \\
\midrule
2 assets & $\det S(t)$ & 66.9\,\% & 0.35 \\
2 assets & min-variance portfolio volatility & 27.2\,\% & 0.325 \\
5 assets & $\det S(t)$ & 108.0\,\% & 0.325 \\
5 assets & $\mathrm{VaR}_{99}$ & 36.1\,\% & 0.275 \\
\bottomrule
\end{tabular}
\end{table}

\begin{remark}
The hypothesis that the linear path yields non-monotone risk while the geodesic does
not was \emph{not} confirmed: an example was found in which both are non-monotone.
Non-monotonicity is not a distinguishing feature; the distortion magnitudes are.
\end{remark}

\section{Information geometry of calibration}
\label{sec:fisher}

\subsection{Two metrics, one answer}

On the parameter space $\theta=(\alpha,\beta,\nu,\rho)$ we build two metrics: the
vega-weighted metric of smile sensitivity,
\begin{equation}
G_{ij}=\sum_k w_k\,
\frac{\partial\sigma_{\mathrm{BS}}(K_k)}{\partial\theta_i}\,
\frac{\partial\sigma_{\mathrm{BS}}(K_k)}{\partial\theta_j}
\label{eq:Gsmile}
\end{equation}
and the Fisher--Rao metric of the terminal distribution, obtained via
Breeden--Litzenberger from the same Hagan approximation (so that the comparison rests
on equal asymptotic footing). Derivatives are computed by complex-step
differentiation and cross-checked against Richardson extrapolation to a maximum
relative disagreement of $\num{2.2e-11}$ \textbf{(measured)}.

Both metrics single out the same soft direction: the cosine between the softest
eigenvectors is $0.9944$--$0.99998$ over $T\in[0.1,2]$ \textbf{(measured)}. In
practice this means that the cheaply computable vega metric carries the same information
as the theoretically correct Fisher metric.

\begin{remark}[limit of validity]
At $\nu^2T=1.25$ the density implied by Hagan's formula goes negative on 761 of 4000
grid points (minimum $-1.14$); this is the known arbitrage pathology, here measured. All
conclusions of this section are restricted to $T\le2$.
\end{remark}

\subsection{The $\beta$--$\rho$ degeneracy as a geometric fact}

The condition number of the metric over all strike sets with $\ge5$ strikes and
$T\in[0.1,5]$ is $\num{5.3e4}$--$\num{1.5e8}$ (for the wide 13-strike set,
$\num{2.2e5}$--$\num{3.6e7}$; the worst conditioning belongs to the narrow 5-strike
set), and the softest eigenvector carries 96.3--97.5\,\% of its norm in the
$(\beta,\rho)$ plane under vega weighting, 98.2--98.9\,\% under equal weighting,
over $T\in[0.1,2]$ \textbf{(measured)}. At $T=1$ with 13 strikes it equals
$(\alpha,\beta,\nu,\rho)=(-0.006,\,-0.906,\,-0.158,\,+0.392)$: almost pure
$\beta$, compensated by $\rho$.

\begin{table}[t]
\centering
\caption{Parameter ranges indistinguishable from the smile within a stated
tolerance. $T=1$, 13~strikes log-spaced over $K/F\in[0.6,1.6]$,
$\theta_0=(0.25,\,0.6,\,0.5,\,-0.4)$. From $\theta_0$ the parameters move along the
softest eigenvector of the vega-weighted metric \eqref{eq:Gsmile} without
re-optimisation; each endpoint is where the vega-weighted RMS smile deviation reaches
the tolerance (bisection). Re-optimising $(\alpha,\nu,\rho)$ at each $\beta$ can only
widen the ranges, so they are lower bounds. At $25\bp$ the upper end lies beyond the
search limit $\beta=0.883$, where the deviation is $11.9\bp$ \textbf{(measured)}. Last column:
profiling, i.e.\ $(\alpha,\nu,\rho)$ re-optimised at each $\beta$ (same weighting and
tolerance; at $10\bp$ the upper end is beyond the grid limit $\beta=0.99$) \textbf{(measured)}.}
\label{tab:degen}
\begin{tabular}{@{}llll@{}}
\toprule
Tolerance & Soft direction: $\beta$ & Compensating $\rho$ & Profiling: $\beta$ \\
\midrule
$5\bp$ & $0.416$--$0.773$ & $-0.321$ \dots $-0.475$ & $0.316$--$0.871$ \\
$10\bp$ & $\mathbf{0.317}$--$\mathbf{0.858}$ & $-0.278$ \dots $-0.511$ & $0.015$--${\ge}0.99$ \\
$25\bp$ & $0.119$--${>}0.883$ & $-0.192$ \dots ${<}{-0.522}$ & $0$--$1$ \\
\bottomrule
\end{tabular}
\end{table}

Along the soft direction alone, without re-optimising the other parameters, more than half
of the physical range of $\beta$ (54\,\%) is indistinguishable at a realistic $10\bp$
tolerance and more than three quarters at $25\bp$; with profiling these shares grow to at
least 97\,\% at $10\bp$ and the whole of $[0,1]$ at $25\bp$ (Table~\ref{tab:degen}). This is the
geometric answer to whether $\beta$ can be calibrated from the smile: from a single
maturity, only to within about $\pm0.27$, and that along the soft direction alone. A term
structure helps but does not resolve it: adding maturities improves the condition
number by roughly one order of magnitude ($\num{3.65e5}\to\num{3.6e4}$ for three
tenors), while the $(\beta,\rho)$ share of the soft direction barely moves
(96.6--97.3\,\%). This is consistent with Proposition~\ref{prop:decomp}: $\rho$
enters the smile only as a hypercyclic shift and adds no shape information
independent of $\beta$. On market FX smiles, with five quotes per tenor, the whole
interval $\beta\in[0,1]$ is indistinguishable at the bid-ask tolerance, and the degeneracy
is stronger than for this synthetic smile at tight tolerances: by the same profiling on an
11-point grid of $\beta$, 91\,\% of the grid against 45\,\% at $5\bp$
(Section~\ref{sec:market-sabr}).

\subsection{The natural gradient: a refuted hypothesis}

A comparison on synthetic smiles with $3\bp$ noise, identical starting points and
identical stopping criteria \textbf{(measured)}: Euclidean gradient descent takes
833 iterations, the natural gradient (preconditioned by $G^{-1}$ with damping) takes
43, and Levenberg--Marquardt takes 2. The natural gradient's 19-fold
speed-up over plain descent is real and traces directly to the ill-conditioning found
above, but it does not close the gap to a Gauss--Newton-type method. All three land
in the same degenerate neighbourhood (recovery error $0.10$, $0.10$, $0.04$),
because the smile cannot distinguish those points; this is a property of the data
rather than of the optimiser.

The natural gradient's real advantage is invariance under reparametrisation. The
full iteration counts are invariant for neither method (line search and trust region
are themselves chart-dependent: ratios $3.1$ and $2.95$). But if the
geometric object is isolated (the descent direction computed in
$(\alpha,\beta,\log\nu,\artanh\rho)$ and pushed back to the original coordinates by
the exact chain-rule Jacobian), its cosine with the native direction is
$0.9957$ on average (minimum $0.930$) for the plain gradient and $1.0000000000$
(norm ratio $1\pm\num{5.9e-13}$) for the natural gradient \textbf{(measured)}, as
theory requires, since $-G^{-1}\nabla f$ transforms as a tangent vector.

\paragraph{Verdict.} The natural gradient buys invariance and conditioning, not
speed. Given a working Levenberg--Marquardt it is not needed for speed; it is needed
when the result must not depend on whether one calibrates $\nu$ or
$\log\nu$.

\begin{figure}[t]
\centering
\includegraphics[width=\textwidth]{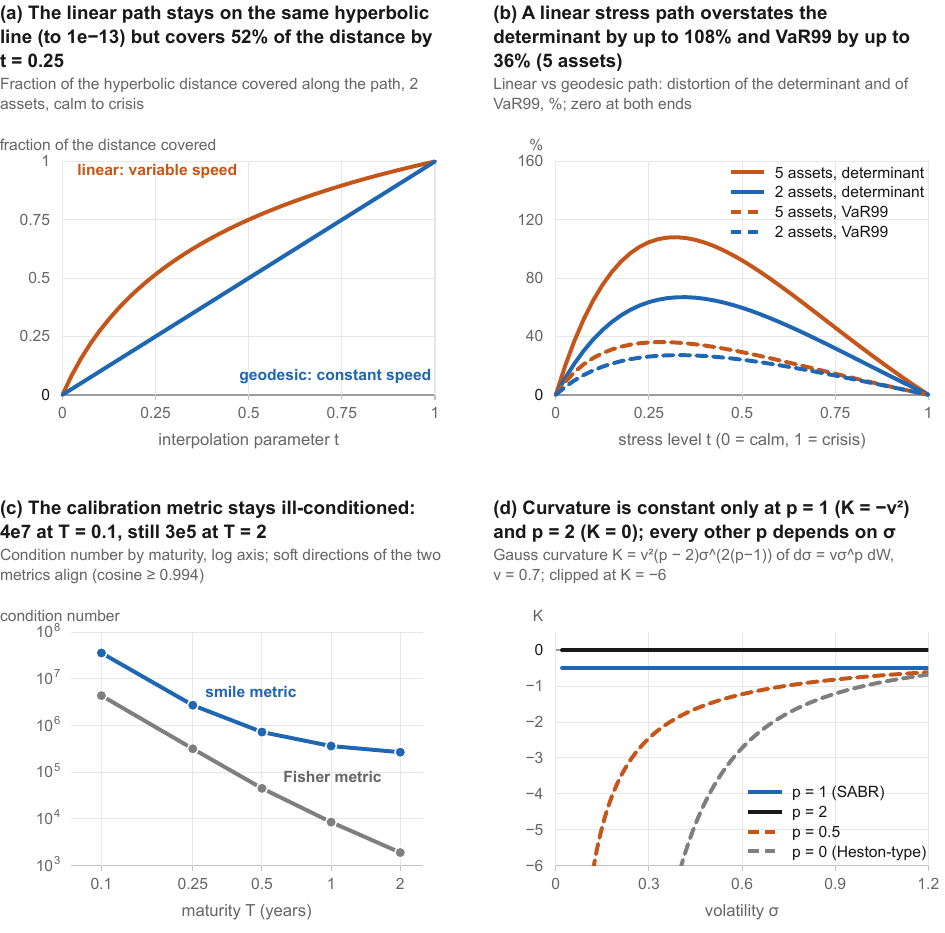}
\caption{Four applications. \textbf{(a)}~Both interpolation paths in $\SPD(2)$ lie
on the same hyperbolic line, but only the geodesic traverses it at constant speed.
\textbf{(b)}~The distortion of a linear stress path peaks mid-path.
\textbf{(c)}~Condition number of the calibration metric by maturity; the soft
direction is almost the pure $(\beta,\rho)$ plane. \textbf{(d)}~Curvature of the
family $\dd\sigma=\nu\sigma^p\dd W_2$: constant only at $p=1$ and $p=2$.}
\label{fig:apps}
\end{figure}

\section{A curvature taxonomy of stochastic-volatility models}
\label{sec:taxonomy}

\subsection{Closed form}

For the family
\begin{equation}
\dd F=\sigma F^\beta\,\dd W_1,\qquad \dd\sigma=\nu\sigma^p\,\dd W_2,\qquad
\dd\langle W_1,W_2\rangle=\rho\,\dd t
\label{eq:family}
\end{equation}
the Gauss curvature of the induced metric is obtained in closed form
\textbf{(exact)}, with an independent finite-difference check to $\num{2e-8}$
\textbf{(measured)}:
\begin{equation}
\boxed{\;K(\sigma;p,\nu)=\nu^2\,(p-2)\,\sigma^{2(p-1)}\;}
\label{eq:Kfamily}
\end{equation}
The formula depends on neither $\beta$ nor $\rho$: \emph{neither the choice of CEV
exponent nor the correlation affects the curvature}, which is determined solely by
the volatility dynamics.

\begin{proposition}[all constant-curvature cases]
\label{prop:const}
$K$ is a monomial $c\sigma^a$ with $c=\nu^2(p-2)$, $a=2(p-1)$, and is constant on an
open interval if and only if $a=0$ or $c=0$. For $\nu\ne0$ this gives exactly two
solutions: $p=1$ (SABR, $K=-\nu^2$, the hyperbolic case) and $p=2$ ($K=0$, flat).
\end{proposition}

The a-priori hypothesis that ``$p=1$ is the unique constant-curvature case'' is
therefore \emph{false as literally stated}, but true in the substantive sense: SABR
is the unique case of \emph{nonzero} constant curvature, the unique hyperbolic one.
The case $p=2$ corresponds to $\dd\sigma=\nu\sigma^2\dd W_2$, which is the 3/2 model
$\dd v=\kappa v(\theta-v)\,\dd t+\xi v^{3/2}\dd W_2$ \cite{Lewis2000} written in
$\sigma=\sqrt v$ (with $\nu=\xi/2$); its geometry is flat, so geodesics are straight lines
in suitable coordinates. Section~\ref{sec:market-p} fits it to market smiles.

The practical content of Proposition~\ref{prop:const}: constant curvature is the property
that makes closed-form geodesics, and hence a closed-form leading-order smile,
possible. Non-constant curvature forces numerical geodesics.

\subsection{The curvature of Heston}

For the Heston model
\begin{equation}
\dd S=\sqrt{v}\,S\,\dd W_1,\qquad \dd v=\kappa(\theta-v)\,\dd t+\xi\sqrt{v}\,\dd W_2
\label{eq:heston}
\end{equation}
the drift does not enter the metric (only the diffusion does), and the curvature is
\textbf{(exact)}
\begin{equation}
K_{\text{Heston}}(v)=-\frac{\xi^2}{2v}.
\label{eq:Kheston}
\end{equation}
It depends only on the vol-of-vol $\xi$ and the current variance $v$, \emph{not}
on $S$, $\kappa$, $\theta$ or $\rho$ ($\rho$ enters the metric tensor but cancels
exactly out of the scalar curvature). Consistency with \eqref{eq:Kfamily} is
verified: $\sqrt{v}$ has constant It\^o diffusion coefficient $\xi/2$ (the classical
CIR fact), so Heston is the $p=0$ branch with $\nu_{\text{eff}}=\xi/2$.

The curvature is constant for no parameter values other than $\xi=0$. For realistic
parameters ($v_0=0.04$, $\kappa=2$, $\theta=0.04$, $\xi=0.3$, Feller ratio $1.78$)
the exact 1--99\,\% range of $v$ over one year is $[0.0023,\,0.138]$, giving
$K\in[-19.57,\,-0.326]$ with $K(v_0)=-1.125$ \textbf{(measured)}: a 60-fold spread
(the ratio equals $v_{\text{hi}}/v_{\text{lo}}=0.138/0.0023=60.0$ exactly, since
$K\propto1/v$), with a 17.4-fold deviation from the ATM value at the low end and
$-71\,\%$ at the high end. Over a weekly horizon in a narrow band around the money
the spread falls to $\approx13\,\%$. This is the region where a SABR-like
approximation is defensible.

\subsection{Numerical geodesics and the price of the approximation}

We built a geodesic solver for the non-constant-curvature case (shooting on the
initial direction with symbolically derived Christoffel symbols); unit speed is
conserved to $\num{1e-14}$ and the solution is stable under resolution refinement to
$\num{1e-9}$ \textbf{(measured)}. A caveat: the alternative method of
minimising a discretised length on an $x$-monotonic grid errs by up to $8.75\,\%$
for deep out-of-the-money strikes under strong negative correlation, because the
true minimal geodesic is not $x$-monotonic there; near the money the two methods
agree to $0.2\,\%$.

The reference is the COS method \cite{FangOosterlee2008} on the Heston
characteristic function, validated to 12 significant figures against direct
Gil-Pelaez quadrature and against Monte Carlo. The accuracy of the geometric smile
is given in Table~\ref{tab:heston}; the near-the-money error grows as
$T^{0.9\text{--}0.95}$, consistent with an $O(T)$ correction beyond the leading
order.

\begin{table}[t]
\centering
\caption{Error of the geometric Heston smile against the exact price
\textbf{(measured)}.}
\label{tab:heston}
\begin{tabular}{@{}lll@{}}
\toprule
Maturity & Near the money & At 20\,\% OTM \\
\midrule
1 week & $\le4.1\bp$ ($K\in[97.5,120]$); $-10.6\bp$ at $K=95$ & $-212\bp$ \\
1 month & $\le16.7\bp$ ($K\in[95,110]$) & $-186\bp$ \\
3 months & $\le46.8\bp$ ($K\in[90,110]$) & $-123\bp$ \\
\bottomrule
\end{tabular}
\end{table}

The approximation breaks down in three places, each with a clear geometric cause:
far strikes (the connecting geodesic traverses a region where the curvature deviates
strongly from its at-the-money value), long maturities (departure from the
asymptotic regime), and the neighbourhood of $v\to0$ (the metric diverges as $1/v$
and the integration becomes stiff).

\begin{figure}[t]
\centering
\includegraphics[width=\textwidth]{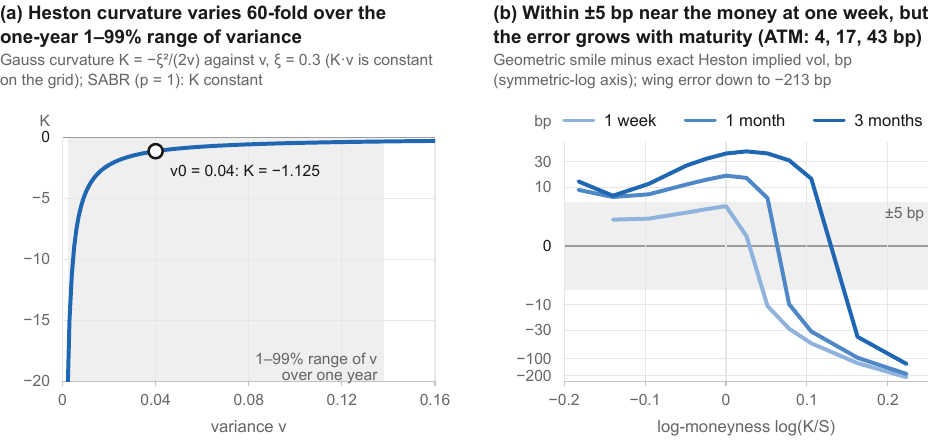}
\caption{Non-constant curvature costs the model its closed form.
\textbf{(a)}~$K_{\text{Heston}}=-\xi^2/(2v)$ against SABR's constant $K=-\nu^2$;
grey marks the realistic one-year range of $v$. \textbf{(b)}~Error of the geometric
smile against the exact Heston price by maturity and strike.}
\label{fig:heston}
\end{figure}

\section{Validation of the SABR asymptotics}
\label{sec:validation}

For completeness we report the measured accuracy of the leading order in the
constant-curvature case. At $\beta=1$ the geometric formula
$\sigma_{\mathrm{BS}}=|\log(F/K)|/d(K)$ and the leading part of Hagan's formula agree
to $\num{1.2e-11}\bp$ \textbf{(measured)}, as they must by the identity
$\nu d=|x_H|$. Against Monte Carlo the mean absolute error is $2.2\bp$ at one week
with a simulation noise floor of $2.1\bp$ and grows to $32.8\bp$ at two years; the
measured log-log slope of $0.73$--$0.88$ against the theoretical~1 indicates residual
finite-time effects. At $T=2$ years pure geometry ($32.8\bp$) is more accurate than
the full Hagan formula ($60.8\bp$): Hagan's series is truncated too, and its
$O(T)$ correction becomes an error source of its own at long maturities
\textbf{(measured)}.

The geodesic is the most likely path only in the small-time limit: the RMS deviation
of the conditionally averaged path from the geodesic is $16.8\,\%$ at $T=1$,
$4.5\,\%$ at $T=0.25$ and $1.7\,\%$ at $T=1/12$ \textbf{(measured)}. A comparison
with the exact McKean heat kernel \cite{McKean1970} on $\Hyp$ shows that the
van~Vleck--Morette factor $\sqrt{d/\sinh d}$ is not cosmetic in the wings (without it
the error is fourfold at $d=5$), while the residual in the SABR density at $\rho=0$
is quantitatively attributed to an uncomputed path functional
$\mathbb{E}[e^{-V_T/8}\mid\cdot]$, and the residual agrees with an independently
computed Jensen gap to three significant figures.

\begin{figure}[t]
\centering
\includegraphics[width=\textwidth]{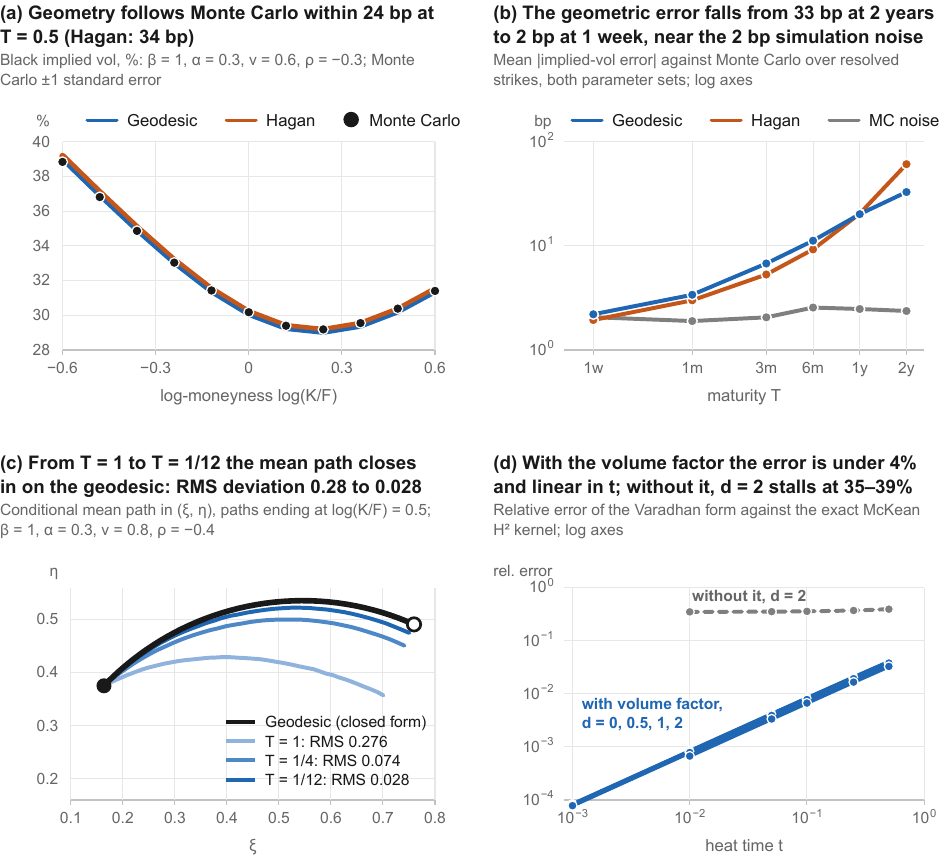}
\caption{Validation of the leading order for SABR. \textbf{(a)}~The smile: geometry,
Hagan, and Monte Carlo. \textbf{(b)}~Mean error by maturity; the simulation noise
floor is shown in grey. \textbf{(c)}~The conditionally averaged path approaches the
geodesic as $T\to0$. \textbf{(d)}~Varadhan asymptotics against the exact McKean
kernel: the volume factor is necessary.}
\label{fig:validation}
\end{figure}

\section{Evidence from market data}
\label{sec:market}

The results above rest on exact identities and on synthetic experiments. This section
tests the measurable claims against market quotes. Two questions are asked of every
model: how well it fits, and which of its parameters the quotes can determine.

\subsection{Data}

\paragraph{FX volatility smiles.} Daily bid and ask
quotes for six currency pairs (EURUSD, USDJPY, GBPUSD, AUDUSD, USDCHF, USDCAD) at three
tenors (1M, 3M, 1Y): at-the-money volatility, 25- and 10-delta risk reversals and
butterflies, spot and forward points. The dataset spans 2012-12-20 to
2026-12-04 and covers 18 pair--tenor series. The analyses below use the
available complete five-quote smiles in their respective subsamples;
we give the sample size for each comparison. Wing volatilities
are $\sigma_{\mathrm{ATM}}+\mathrm{BF}\pm\mathrm{RR}/2$; strikes follow from the forward
delta without premium adjustment, with the delta-neutral straddle
$K=F e^{\sigma^2T/2}$ at the money. The premium-adjusted and spot-delta conventions of
some pairs and tenors can shift the strike attached to a quote. The
reported identifiability results are conditional on the convention used
for this conversion. The tolerance at each point is the half bid-ask
spread, wings combining the ATM, butterfly and half risk-reversal spreads in quadrature;
its median over all smiles is $29\bp$ (RMS over the five points).

\paragraph{Asset returns.} Daily closing prices of ten US exchange-traded funds (SPY,
TLT, IEF, GLD, EFA, EEM, LQD, HYG, VNQ, DBC), 2007-06-04 to 2026-12-04, 4907 daily log
returns; a robustness set of eight funds (without HYG and DBC) starts in 2005.

\subsection{SABR on FX smiles: $\beta$ is invisible}
\label{sec:market-sabr}

With $\beta=1$, the FX market convention, SABR fits a weekly subsample of 13\,026
smiles with a median RMS residual of $2.1\bp$; 99.9\,\% of smiles are fitted inside the
bid-ask spread at all five points \textbf{(measured)}. The identifiability question of
Section~\ref{sec:fisher} is answered by profiling: on a monthly subsample of 3110 smiles,
$\beta$ is fixed on an 11-point grid over $[0,1]$ and $(\alpha,\nu,\rho)$ are re-fitted
at each value (Table~\ref{tab:market-beta}).

\begin{table}[t]
\centering
\caption{Share of $\beta\in[0,1]$ indistinguishable from the best fit on market FX
smiles (3110 smiles, 6 pairs, 3 tenors) \textbf{(measured)}, against the synthetic
13-strike smile of Table~\ref{tab:degen}. Market method (market column and the first
synthetic column): $\beta$ on the 11-point grid $\{0,0.1,\dots,1\}$, $(\alpha,\nu,\rho)$
re-fitted at each $\beta$, unweighted RMS over the quotes, share = number of grid points
with RMS within the tolerance divided by 11; for the synthetic smile the bid-ask row uses
$29\bp$. Soft direction (last column): walk along the soft direction, vega-weighted RMS,
no re-optimisation.}
\label{tab:market-beta}
\begin{tabular}{@{}lrrr@{}}
\toprule
 & & \multicolumn{2}{c}{Synthetic, 13 strikes} \\
\cmidrule(l){3-4}
Tolerance (RMS) & Market FX, 5 quotes & market method & soft direction \\
\midrule
bid-ask (median $29\bp$) & 99.9\,\% & 100\,\% & --- \\
$10\bp$ & 98.7\,\% & 82\,\% & 54\,\% \\
$5\bp$ & 90.6\,\% & 45\,\% & 36\,\% \\
$2\bp$ & 44.1\,\% & 9\,\% & --- \\
\bottomrule
\end{tabular}
\end{table}

At the bid-ask tolerance the whole interval $\beta\in[0,1]$ is indistinguishable in
99.9\,\% of smiles; the compensating correlation moves from $-0.133$ at $\beta=0$ to
$-0.216$ at $\beta=1$ in the median. Measured by the same method, the synthetic smile is
also fully degenerate at $29\bp$ (100\,\%); the market smiles are more degenerate at tight
tolerances (91 against 45\,\% at $5\bp$, 44 against 9\,\% at $2\bp$, 98.7 against
82\,\% at $10\bp$), because five quotes from the 10-delta put to the 10-delta call span
only a few per cent of moneyness at short tenors, against log-moneyness from $-0.51$ to
$+0.47$ in the synthetic smile. This
is the empirical form of the gauge statement of Section~\ref{sec:hidden} and the reason
the FX market fixes $\beta=1$.

The calibrated smiles also stay inside the formula's arbitrage-free domain: $\nu^2T$ has
median $0.25$, $0.33$ and $0.48$ at 1M, 3M and 1Y, 99th percentile $0.59$--$0.82$, and
only 0.04\,\% of smiles exceed the value $1.25$ at which the Hagan density turns negative
(Section~\ref{sec:fisher}) \textbf{(measured)}.

\subsection{Which curvature does the market choose?}
\label{sec:market-p}

Formula \eqref{eq:Kfamily} orders a one-parameter family of geometries by the vol
elasticity $p$. In the coordinate $\sigma=\sqrt v$ the Heston model is the $p=0$ branch,
lognormal SABR is $p=1$, and the 3/2 model $\dd v=\kappa v(\theta-v)\,\dd t+\xi
v^{3/2}\dd W$ \cite{Lewis2000} is $p=2$, the flat case of
Proposition~\ref{prop:const} ($\dd\sigma=(\xi/2)\sigma^2\dd W$ up to drift). We fit the
leading-order geometric smile $\sigma_{\mathrm{BS}}=|k|/d(k)$ of each member to market 1M
smiles. The distance to the strike line is found by Hamiltonian shooting: the metric does
not depend on $x$, so the $x$-momentum $c$ is conserved, the transversality condition at
the strike line is $p_\sigma=0$, and the terminal volatility is $1/|c|$. The scaling
$\sigma\to\sigma_0\sigma$ reduces the smile to a function of $k/\sigma_0$,
$\nu\sigma_0^{p-1}$ and $\rho$. At $p=1$ the solver reproduces the closed form of
Section~\ref{sec:hyper} to a relative $\num{2e-5}$ or better \textbf{(measured)}.

\begin{table}[t]
\centering
\caption{Leading-order geometric smile of $\dd\sigma=\nu\sigma^p\,\dd W_2$ ($\beta=1$)
fitted to 515 market 1M smiles (84--87 per pair); three parameters per smile and $p$
\textbf{(measured)}.}
\label{tab:market-p}
\begin{tabular}{@{}lrrrrr@{}}
\toprule
$p$ & 0 & 0.5 & 1 & 1.5 & 2 \\
 & Heston-type & & SABR & & 3/2, flat \\
\midrule
median RMS ($\mathrm{bp}$) & 1.29 & 1.40 & 1.99 & 2.84 & 3.71 \\
best fit for & 56.3\,\% & 28.5\,\% & 11.3\,\% & 3.1\,\% & 0.8\,\% \\
\bottomrule
\end{tabular}
\end{table}

The ordering is monotone (Table~\ref{tab:market-p}) and significant (paired Wilcoxon on
509 smiles: $p=0$ against $p=1$, $\num{1.6e-21}$; $p=1$ against $p=2$, $\num{9e-84}$;
$p=0$ against $p=0.5$ not distinguished, $0.41$), and it holds in five of the six pairs;
USDJPY prefers $p\approx0.5$. The market chooses curvature that grows in magnitude at
low volatility, $|K|\propto\sigma^{-2}$, over SABR's constant curvature, and the flat 3/2
geometry fits worst. The effect is real but small: at the bid-ask tolerance all five
values of $p$ are indistinguishable in 99.8\,\% of smiles, all five lie within $1\bp$ of
the best fit in 12.6\,\% and within $0.5\bp$ in 3.7\,\%. Curvature is ranked by the market
only at sub-basis-point precision. Caveats: leading order, with no $O(T)$ term at
$\nu^2T\approx0.25$, and $\beta=1$ throughout.

\paragraph{Heston and Bates.} The exact models of the two ends of the family were fitted
jointly to all 15 quotes of a pair-day (three tenors) on 1025 monthly pair-days, with the
COS method \cite{FangOosterlee2008} validated against the reference pricer to
$0.08$ vol-bp (Table~\ref{tab:market-hb}). Heston leaves a median error of $11.2\bp$
and fits inside bid-ask at all 15 quotes on 53\,\% of days; every calibration violates
the Feller condition (median $2\kappa\theta/\xi^2=0.47$). Its softest direction is almost
pure mean reversion (median norm share: $\kappa$ 0.82, $\xi$ 0.11, $\theta$ 0.05), and on
a stratified subsample of 343 pair-days 83\,\% of a logarithmic grid
$\kappa\in[0.1,12]$ is indistinguishable at bid-ask, 39\,\% at $10\bp$: a measurement
of the $\kappa$--$\xi$ trade-off in the decay of the skew with maturity. Adding Merton
jumps (Bates \cite{Bates1996}) halves the short-end error, but the jump intensity and
size are not separately identified: in 34\,\% of fits the pair $(\lambda,\delta)$ sits on
a bound and slides along the ridge $\lambda\delta^2\approx\text{const}$ towards
frequent small jumps. Only the jump variance is determined (median 21\,\% of instantaneous
variance). Jumps add short-dated variance and tail mass that no diffusion metric
carries, which is where Heston fails.

\begin{table}[t]
\centering
\caption{Heston and Bates on 1025 FX pair-days, joint fit to three tenors (median RMS in
basis points) \textbf{(measured)}.}
\label{tab:market-hb}
\begin{tabular}{@{}lrrrrr@{}}
\toprule
Model & Parameters & 1M & 3M & 1Y & inside bid-ask \\
\midrule
Heston & 5 & 11.9 & 11.1 & 8.5 & 53\,\% \\
Bates & 8 & 6.1 & 7.7 & 4.6 & 74\,\% \\
\bottomrule
\end{tabular}
\end{table}

The stationary spread of the Heston curvature $K=-\xi^2/(2v)$ over the 1--99\,\% band of
the variance correlates with the misfit (Spearman $0.37$ pooled, $0.28$--$0.49$ within
pairs), while the curvature at the current variance does not predict the 1M error
($-0.04$). The spread is a monotone function of the Feller ratio alone, so this restates
the Feller effect geometrically (the variance reaches the region where the curvature
diverges) rather than adding independent information.

\subsection{The maturity structure: same geometry, different dynamics}
\label{sec:market-skew}

The drift does not enter $g=a^{-1}$, so the mean-reverting $\lambda$-SABR model
\cite{HL2008} has exactly the metric of SABR and the same leading-order smile; only the
dependence on maturity can differ. To first order in $\nu$, one exponential mean-reversion
factor gives the ATM skew
\begin{equation}
\mathcal{S}(T)=\frac{\rho\nu}{2}\,h(\lambda T),\qquad h(z)=\frac{2(z-1+e^{-z})}{z^2},
\label{eq:skew-ou}
\end{equation}
while a power-law kernel, as in rough volatility, gives $\mathcal{S}(T)=c\,T^{-\gamma}$
with $\gamma=\tfrac12-H$ (see \cite{AlosLeonVives2007,Fukasawa2011,Gatheral2018}). Both have two
parameters, so three tenors leave one degree of freedom. Taking the skew as
$\rho_T\nu_T/2$ from SABR fitted per tenor on the 1025 aligned pair-days (median fit RMS
$1.9$, $2.2$ and $2.4\bp$ at 1M, 3M and 1Y; 950 days with a skew of constant sign), the
power law fits better on 68\,\% of days (median log-RMSE $0.031$ against $0.066$; paired
Wilcoxon $\num{2e-45}$), and in every pair, from 58\,\% (USDJPY) to 76\,\% (AUDUSD)
\textbf{(measured)}. The median exponent is $\gamma=0.27$ (interquartile range
$0.15$--$0.39$), i.e.\ $H\approx0.23$. A Markov factor that shares SABR's geometry does
not reproduce the observed decay of the skew: the geometry fixes the short end, the
dynamics the term structure. Caveats: first order in $\nu$, three maturities, and skews
taken from Hagan fits that already contain an $O(T)$ correction.

\subsection{Covariance averaging out of sample}
\label{sec:market-cov}

The protocol of Section~\ref{sec:swelling} was repeated on the ETF returns. At each
monthly rebalancing date the past $n$ non-overlapping windows of $w$ days give $n$ sample
covariances; these are averaged, the minimum-variance portfolio is built from the average,
and the risk it reports is compared with the risk it realises over the next $h$ days.
Intervals are 95\,\% moving-block bootstrap intervals over rebalancing dates (block 6,
4000 resamples). Besides the Euclidean, log-Euclidean and Karcher means we include the
Bures--Wasserstein barycentre \cite{AlvarezEsteban2016,Bhatia2019}, the Ledoit--Wolf
estimator with constant-correlation target \cite{LedoitWolf2004b} on the pooled sample,
and a Karcher mean corrected for the bias of the logarithm of a Wishart matrix: for
$S=W_p(n,\Sigma)/n$ the mean log-eigenvalue is shifted by
$b=\tfrac1p\big[\sum_{i=1}^p\psi\big(\tfrac{n-i+1}2\big)+p\log\tfrac2n\big]$
\cite{Muirhead1982} (checked against simulation: $-0.3410$ against $-0.3411$ at $n=20$,
$p=10$), and the corrected mean is $e^{-b}$ times the Karcher mean. The rescaling changes
the reported risk, not the portfolio.

\begin{table}[t]
\centering
\caption{Risk under-report, $\exp\overline{\log(\text{realised}/\text{reported})}-1$, of
minimum-variance portfolios on ten US ETFs, 2007--2026 (159--221 rebalancing dates)
\textbf{(measured)}. $w\times n$: window length in days times number of windows; $h$:
forecast horizon in days.}
\label{tab:market-cov}
\small
\begin{tabular}{@{}lrrrrrr@{}}
\toprule
$w\times n$, $h$ & Euclidean & Bures--W. & log-Eucl. & Karcher & Karcher, corr. & Ledoit--Wolf \\
\midrule
$21\times12$, 21 & $-0.6\,\%$ & $32.2\,\%$ & $43.1\,\%$ & $32.1\,\%$ & $11.4\,\%$ & $-9.5\,\%$ \\
$21\times36$, 63 & $-9.2\,\%$ & $30.0\,\%$ & $43.0\,\%$ & $30.9\,\%$ & $10.4\,\%$ & $-14.5\,\%$ \\
$63\times4$, 63 & $5.8\,\%$ & $15.5\,\%$ & $20.0\,\%$ & $17.7\,\%$ & $12.3\,\%$ & $-3.9\,\%$ \\
$63\times12$, 63 & $-8.8\,\%$ & $6.4\,\%$ & $12.8\,\%$ & $9.9\,\%$ & $4.8\,\%$ & $-14.5\,\%$ \\
$63\times24$, 63 & $-7.4\,\%$ & $10.9\,\%$ & $18.8\,\%$ & $16.4\,\%$ & $11.1\,\%$ & $-11.6\,\%$ \\
\bottomrule
\end{tabular}
\end{table}

The direction of the synthetic result holds in the point estimates
(Table~\ref{tab:market-cov}). The Euclidean mean's interval includes zero
in every configuration; this does not establish unbiasedness. The
geometric averages shown have positive under-report point estimates in
every tested configuration; for the uncorrected Karcher mean, the
interval excludes zero in three of five. The magnitude does not transfer as a statement about
regimes, because on real data two mechanisms act. Running the same pipeline on Gaussian
returns with the full-sample covariance held constant, i.e.\ with no regimes at all, the
Karcher mean still under-reports by $19.9\,\%$, $19.7\,\%$, $7.0\,\%$ and $5.2\,\%$ in
the configurations $21\times12$, $21\times36$, $63\times4$ and $63\times12$: Jensen's
inequality for the logarithm of a noisy estimate. The differences between the observed and Gaussian-control under-report
are $12.2$, $11.3$, $10.7$ and $4.7$ percentage points in those respective
configurations. These residuals are consistent with regime heterogeneity,
but the comparison does not isolate a causal regime effect. The analytic
Wishart adjustment leaves residual under-report of $11.4$, $10.4$,
$12.3$ and $4.8\,\%$, respectively.

Two further results. The Bures--Wasserstein mean, a power mean of order $\tfrac12$ for
commuting matrices, under-reports less than the Karcher mean with 63-day windows (by
$2.1$--$5.5$ points) but not with 21-day windows, where it is more noise-sensitive than
the Karcher mean (26.0\,\% under-report with constant covariance, against 19.5\,\%).
And shrinkage does not lower realised risk: Ledoit--Wolf portfolios over-report risk and
realise $0.3$--$2.3\,\%$ more volatility than the Euclidean ones.

\begin{figure}[t]
\centering
\includegraphics[width=\textwidth]{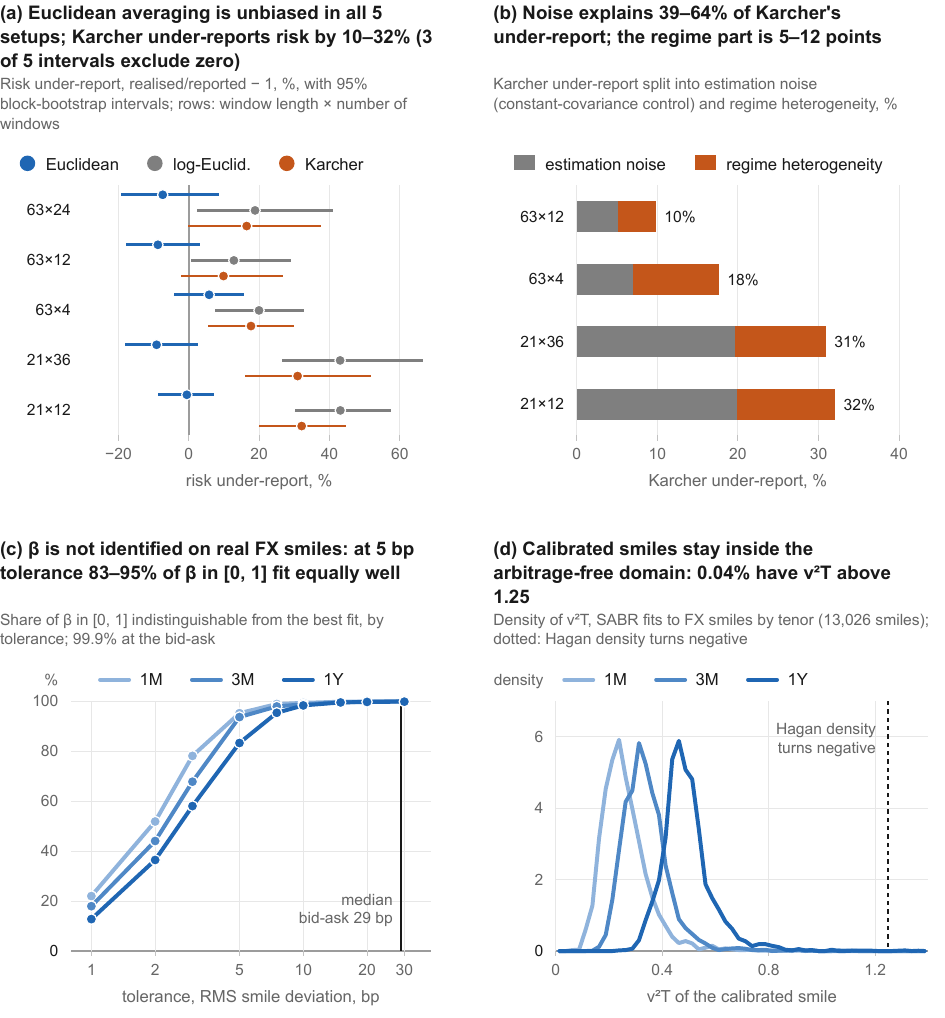}
\caption{Market data, first pass. \textbf{(a)}~Risk under-report of the three averaging
schemes on ten ETFs, with 95\,\% block-bootstrap intervals. \textbf{(b)}~Karcher
under-report split into estimation noise (constant-covariance control) and regime
heterogeneity. \textbf{(c)}~Share of $\beta\in[0,1]$ indistinguishable on FX smiles
against tolerance, by tenor; the vertical line marks the median bid-ask tolerance. \textbf{(d)}~Distribution
of $\nu^2T$ of the calibrated smiles; the dotted line marks where the Hagan density turns
negative.}
\label{fig:market1}
\end{figure}

\begin{figure}[t]
\centering
\includegraphics[width=\textwidth]{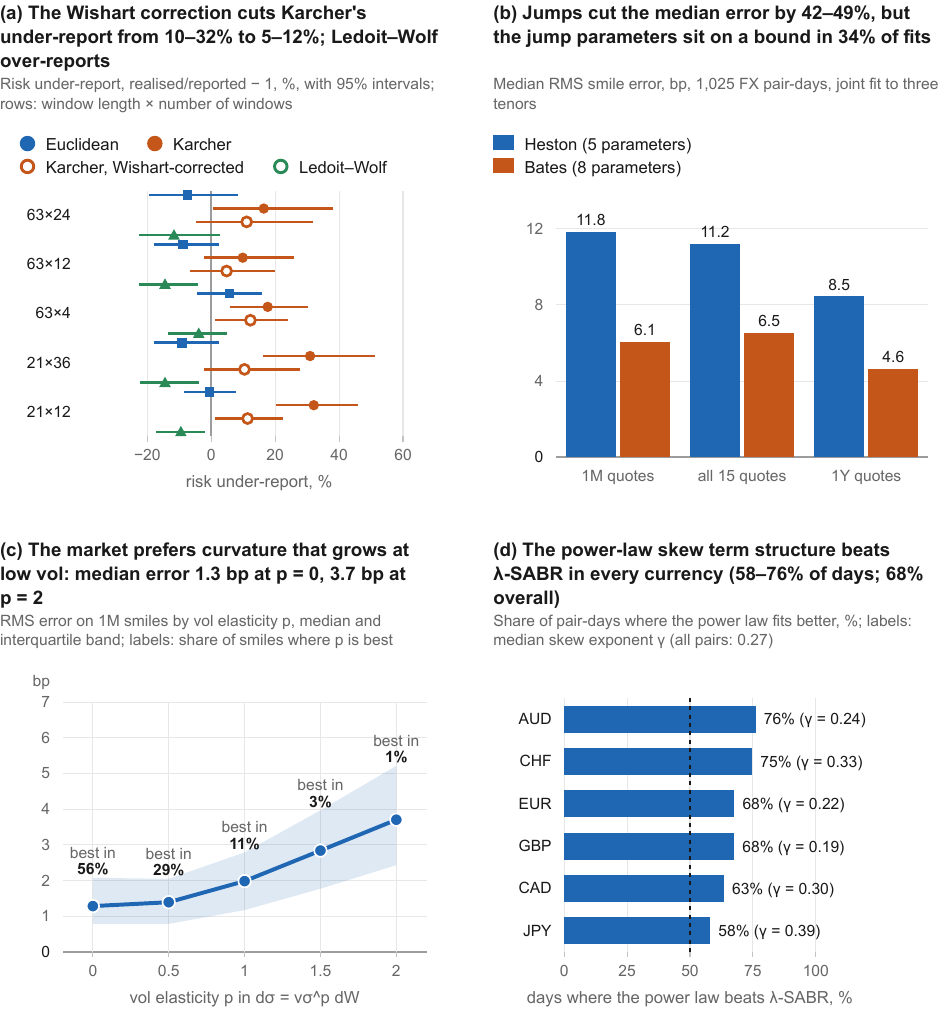}
\caption{Further models on the same data. \textbf{(a)}~Covariance averaging with the
Wishart-corrected Karcher mean and Ledoit--Wolf shrinkage. \textbf{(b)}~Heston against
Bates by tenor. \textbf{(c)}~Fit of the vol-elasticity family $\dd\sigma=\nu\sigma^p\dd W$
on 1M smiles (median and interquartile band) and the share of smiles for which each $p$
is best. \textbf{(d)}~Days on which a power-law skew term structure beats $\lambda$-SABR,
by pair, with the median exponent $\gamma$.}
\label{fig:market2}
\end{figure}

\subsection{What the market data change}

The market tests qualify the earlier results. First, the ETF comparison
retains the direction of the synthetic covariance experiment, but the
magnitude depends on window length and some of it also appears under
constant covariance. Second, the single-tenor FX profiles show weak
identification of $\beta$ at the bid--ask tolerance used here. Third,
the $p\approx0$--$0.5$ models fit the one-month smiles slightly better
than SABR in this exercise, but that ranking generally does not
distinguish them at bid--ask resolution. Finally, a power law fits the
inferred skew term structure better than the one-factor
$\lambda$-SABR benchmark in this three-tenor comparison. This result is
descriptive rather than evidence for a particular stochastic process.

\section{What of this is a working tool}
\label{sec:practice}

\paragraph{Calibration diagnostics before calibration.} The spectrum of
\eqref{eq:Gsmile} shows what the quotes can determine at all. For
SABR: $\beta$ is unidentifiable from a single maturity across $0.317$--$0.858$ at a
$10\bp$ tolerance along the soft direction (from $0.015$ to at least $0.99$ with profiling) and from $0.119$ to beyond $0.88$ at $25\bp$, so $\beta$ should be fixed on
grounds external to the smile. On market FX smiles the whole interval $[0,1]$ is
indistinguishable at bid-ask, as it is for the synthetic smile profiled by the same
method at $29\bp$; at $5\bp$ the shares are 91 and 45\,\% (Section~\ref{sec:market-sabr}). The
computation takes seconds and requires no calibration. For Heston the same diagnostic
flags the mean-reversion speed $\kappa$, and for Bates the split of jump variance into
intensity and size.

\paragraph{Curvature as a solvability criterion.} Formula \eqref{eq:Kfamily} gives
the criterion in one substitution: constant, and a closed form is plausible;
non-constant, and numerical geodesics are required. In the second case the magnitude
of the curvature spread over the state region predicts directly where the approximation
will fail.

\paragraph{Geodesic distances for comparing covariances.} The distance
$\|\log(S_1^{-1/2}S_2S_1^{-1/2})\|_F$ is invariant and meaningful as a distance
between market regimes: suitable for regime clustering, change detection, and
smoothing a covariance time series. It is \emph{unsuitable} for unconditional risk
estimation (Sections~\ref{sec:swelling} and~\ref{sec:market-cov}); if a Karcher mean
is used, the Wishart correction of Section~\ref{sec:market-cov} removes the
noise-induced part of its bias.

\paragraph{Geodesic interpolation for stress tests.} Linear interpolation yields a
mid-path risk distorted by 27--36\,\%, and its notion of ``halfway'' depends on the
parametrisation.

\paragraph{The natural gradient, when invariance matters.} Its use is justified by
the independence of the result from the calibration coordinates, not by speed.

\paragraph{What geometry does not give.} It describes the smooth, leading-order part
of the picture. Probabilistic corrections ($O(T)$ terms, path functionals, the
volume factor) do not follow from it, and they dominate at horizons of order a
year. This is a first approximation with clear structure, not a complete theory.

\section{Status relative to the literature}
\label{sec:lit}

The SABR representation and leading-order geodesic asymptotics build
on \cite{Lesniewski2002,HLW2005,BBF2004,HL2008,GHJ2016}; the
finite-maturity SABR expansion is treated by \cite{Paulot2009}. For Heston,
see \cite{FordeJacquier2009} for the small-time smile and
\cite{FordeJacquierLee2012} for its maturity correction. The corrected
$z$-argument is discussed in \cite{Obloj2007} and used in
\cite{Choi2019}. The geometry and means on $\SPD(n)$ and the swelling
effect are treated in \cite{Moakher2005,Pennec2006,Arsigny2007}; the
natural gradient and information geometry go back to
\cite{Amari1998,Amari2016}. We do not claim priority for these results.

The geometric contribution is an explicit comparison of the
fixed-strike hypercycle and normalized covariance distance identities,
the decomposition of $x_H$ and the distinction between distance
symmetries and smile symmetries. The main empirical contribution is
the set of tests in Section~\ref{sec:market}: profiling parameter
identification on FX quotes, comparing the finite-tenor fits of Heston
and Bates and the skew profiles of one-factor $\lambda$-SABR and a
power law, and evaluating covariance averages out of sample against
realised ETF portfolio risk. The models and estimators are established
\cite{Heston1993,Bates1996,LedoitWolf2004b,AlvarezEsteban2016}; the
comparisons and their limitations are the point of the exercise.

\section*{Reproducibility}
\addcontentsline{toc}{section}{Reproducibility}
\label{sec:repro}

The archive of the paper contains the \LaTeX{} sources, the figures and the Lean file
with its compilation log (see below). The code of the computations and the data are
available on request. Symbolic statements are reproduced by running the corresponding
code modules; numerical ones carry their stated accuracy or standard error.

The algebraic core of Theorem~\ref{thm:hyper}, of the curvature $K=-1/\lambda$ of the metric
$\lambda(\dd\xi^2+\dd\eta^2)/\eta^2$ (with the values $K=-1/2$ and $K=-1$ and the split
\eqref{eq:spdmetric} of Section~\ref{sec:spd}) and of Proposition~\ref{prop:gauge} is
formalised and checked in Lean~4.22.0 without Mathlib: 13 theorems, compiled without errors,
each depending only on the three standard axioms of Lean (\texttt{propext},
\texttt{Classical.choice}, \texttt{Quot.sound}). The transcendental functions and the
analysis (exp, log, tanh, artanh, derivatives, the curvature formula of a conformal metric)
are not checked in Lean; they enter the theorems as substituted expressions. The file
\texttt{HyperbolicCorrelation.lean} and its compilation log are in the directory
\texttt{anc/} of the submission archive.

\section*{Use of generative AI}

The author used Claude Science (Anthropic) to assist with drafting, editing and translation; developing the methodology and proofs; and writing code and performing calculations. The author takes responsibility for the content of this work.

\end{document}